\documentclass[aps,twocolumn,pra,superscriptaddress,amsmath,showpacs,tightenlines]{revtex4-1}
\usepackage{amssymb}
\usepackage{amsmath}
\usepackage{esint}
\usepackage{graphicx}
\usepackage{subfigure}
\usepackage{natbib}
\usepackage{epsfig}
\usepackage{amsfonts}
\usepackage{mathrsfs}
\usepackage{pifont}
\usepackage{xcolor}
\usepackage{soul}
\soulregister\cite{7}
\soulregister\ref{7}
\usepackage[toc,page,title,titletoc,header]{appendix}
\begin{document}

\title{Reservoir-Dependent Gibbs Thermalization and Liouvillian Spectral Analysis of a Two-Atom System}

\author{Hongwei Yu}
\affiliation{Center for Quantum Sciences and School of Physics, Northeast Normal University, Changchun 130024, China}
\author{Dazhi Xu}
\email{xdz@bit.edu.cn}
\affiliation{Center for Technology Research, Key Laboratory of Advanced Optoelectronic Quantum Architecture and Measurements (MOE), State Key Laboratory of Chips and Systems for Advanced Light Field Display, School of Physics,
Beijing Institute of Technology, Beijing 100081, China}

\author{Zhihai Wang}
\email{wangzh761@nenu.edu.cn}
\affiliation{Center for Quantum Sciences and School of Physics, Northeast Normal University, Changchun 130024, China}
\author{Jin Wang}
\email{jin.wang.1@stonybrook.edu}
\affiliation{Department of Chemistry and of Physics and  Astronomy, Stony Brook University, Stony Brook, New York 11794-3400, USA}

\begin{abstract}

Gibbs thermalization is not universally guaranteed in open quantum systems, even when the system is coupled to a thermal reservoir. Here, we investigate how the system-reservoir coupling configuration governs thermalization in a pair of coherently coupled two-level atoms. Using the nonsecular Redfield master equation, we examine three representative configurations: two independent reservoirs, a single local reservoir, and a common reservoir. We find that both the independent- and single-local-reservoir configurations yield a unique canonical Gibbs state, while symmetric coupling to a common reservoir produces two linearly independent stationary states, neither being the Gibbs state. Their convex combinations form a continuous family of asymptotic states that contains the Gibbs state as a specific realization, leading to initial-state-dependent long-time dynamics.
 We show that this nonuniqueness originates from a decoherence-free dark state and is accompanied by the degeneracy of the Liouvillian zero eigenvalue. Breaking the coupling symmetry eliminates the invariant dark-state subspace and yields Gibbs thermalization with a unique global attractor.
 Our results establish a direct connection between reservoir-coupling symmetry, Liouvillian spectral structure, and the uniqueness of Gibbs thermalization, providing insights into the control of thermalization and stationary states in open quantum systems.
\end{abstract}

\maketitle
\section{introduction}

For an undriven quantum system weakly coupled to a thermal environment, the long-time asymptotic state is conventionally expected to approach the Gibbs state $\rho_{\mathrm{G}}=\exp[-H_{S}/(k_{\mathrm{B}}T)]/Z$~\cite{MS1994,JG2009,HT1998,TL2015,AM2009}, where $Z=\operatorname{Tr}\left\{\exp\left[-H_{S}/ (k_{\mathrm{B}}T)\right]\right\}$ is the partition function and $k_{\mathrm{B}}$ is the Boltzmann constant. This expression suggests that the thermal equilibrium state is determined solely by the system Hamiltonian and the reservoir temperature, and therefore provides a universal stationary description of quantum thermalization~\cite{MR2008,HT2016}. However, such a canonical description does not explicitly account for the microscopic structure of the system-reservoir coupling, which can play a crucial role in determining the actual steady-state properties~\cite{FR2026,CD2020}.

For a pair of coupled two-level atoms, three physically distinct system-reservoir coupling configurations can be considered. In the first, each atom is coupled to its own independent thermal reservoir, with the two reservoirs maintained at the same temperature (two independent reservoirs)~\cite{LD2013,MS2008,LA2011,NL2007,LQ2007,IS2008,LZ2018,LDC2013,AK2015}. In the second, only one atom is coupled to a thermal reservoir, while the other interacts with the environment only indirectly through the interatomic coupling (a single local reservoir). In the third, both atoms are collectively
coupled to the same thermal reservoir (a common reservoir)~\cite{FB2010,XZ2011,SF2012,JB2015,XC2008}.
Reservoir coupling architectures strongly influence the stationary states of open quantum systems. In particular, stationary states beyond the Gibbs paradigm may emerge depending on the coupling arrangement. Here we systematically compare three representative coupling configurations and characterize their accessible steady states.

To clarify this issue, we analyze the steady-state dynamics of the coupled two-atom system within the framework of open quantum systems theory~\cite{HP2002,MO1997,AR2012,AJ1987}.  The Redfield master equation~\cite{FB1957,AG1957} is derived from the microscopic system-reservoir interaction Hamiltonian under the Born-Markov approximation. In contrast to the conventional secular Lindblad master equation, the nonsecular Redfield equation retains the cross terms between transitions with different frequencies. These terms may become important when the corresponding transition frequencies are not well separated and can affect both the transient dynamics and the resulting steady states. Moreover, the dissipative coefficients are determined by the reservoir spectral densities, thermal occupation numbers, and microscopic system-reservoir coupling operators~\cite{XC2008,AK2015,JB2015,SF2012}. The nonsecular Redfield equation therefore provides a suitable microscopic framework for examining how different reservoir coupling configurations influence the thermalization and stationary properties of the coupled atomic system.

In this work, we employ the nonsecular Redfield master equation to investigate the dynamics and steady-state properties of two coherently coupled atoms under three distinct system-reservoir coupling configurations. We show that both the two-independent-reservoir and single-local-reservoir configurations lead to the canonical Gibbs state as the unique steady state. By contrast, symmetric coupling to a common reservoir gives rise to two linearly independent  steady states, neither of which coincides with the Gibbs state of the full atomic system. Their convex combinations form a continuous family of asymptotic states determined by the initial condition.
Nevertheless, introducing asymmetric coupling strengths between the two atoms and the common reservoir destroys the dark-state invariant subspace,
lifts the steady-state degeneracy, and establishes the Gibbs state as the unique globally attracting steady state.
 We derive analytical expressions for the two coexisting steady states by solving the stationary Redfield equation and analyzing the spectrum of the corresponding Liouvillian superoperator~\cite{FM2018,JT2021,DF2026,YX2024,HJ1999}. Numerical simulations of the population dynamics further confirm these results and reveal a continuous dependence of the long-time populations on the initial state. We also prove analytically that every asymptotic state accessible in this regime can be expressed as a convex combination of the two  steady states~\cite{VV2014,JT2021}.

The remainder of this paper is organized as follows. In Sec.~\ref{model}, we introduce the Hamiltonian of the coupled two-atom system, the three atom-reservoir coupling configurations, and the corresponding Redfield master equations. In Sec.~\ref{Gibbs}, we investigate Gibbs thermalization in the two-independent-reservoir and single-local-reservoir configurations. In Sec.~\ref{Bistable}, we analyze the multiple steady states supported by the common-reservoir configuration and their dependence on the initial state. Finally, we summarize our main findings in Sec.~\ref{conclusion}.

\section{Redfield Master Equation}
\label{model}
\subsection{Model and Hamiltonian}

\begin{figure}
\begin{centering}
\includegraphics[width=1.0\columnwidth]{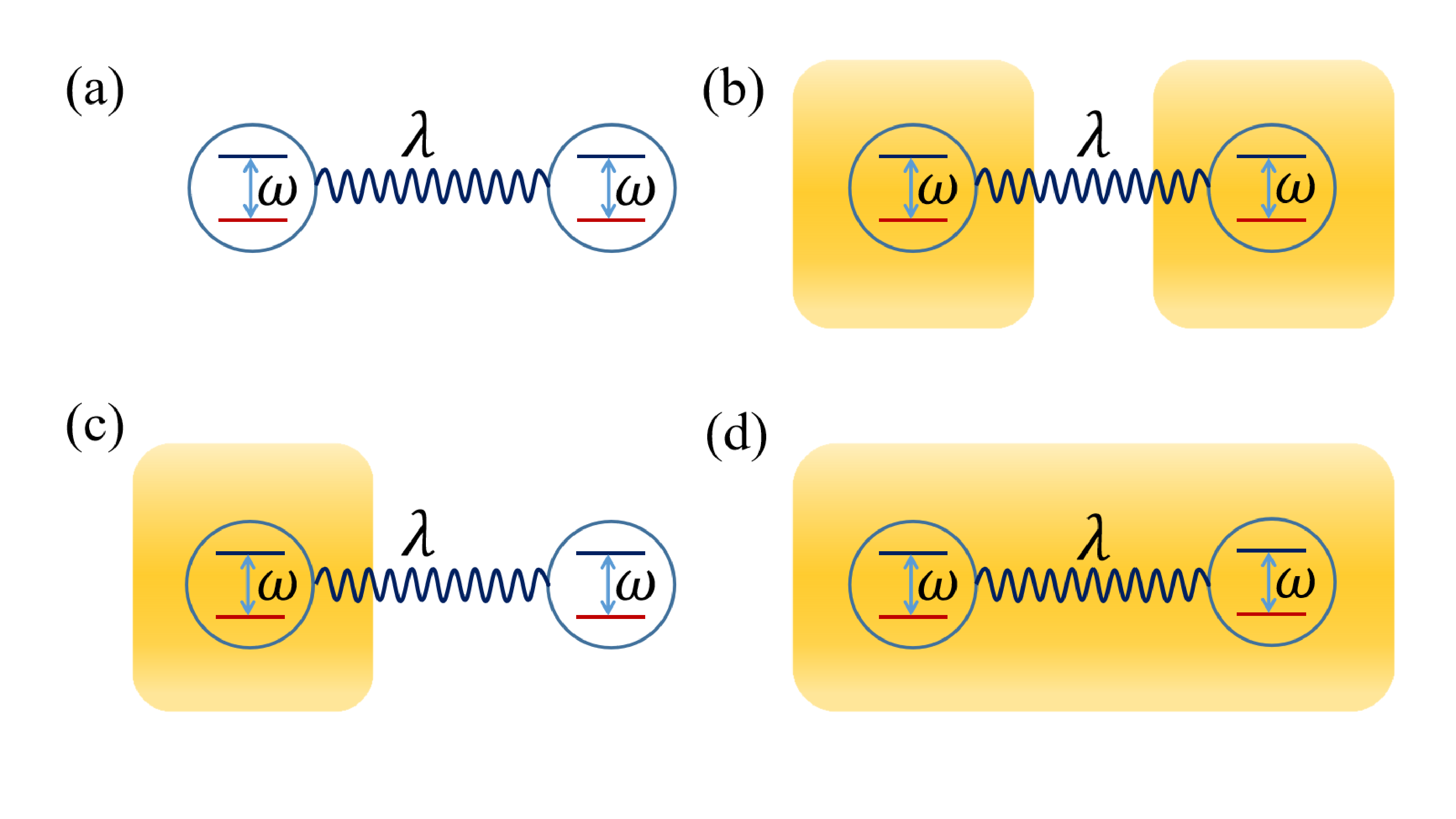}
\par\end{centering}
\caption{Schematic illustration of the coupled two-level atomic system under four different configurations. (a) Closed-system configuration, where two atoms are coherently coupled in the absence of thermal reservoirs. (b) Two-independent-reservoir configuration, where each atom is coupled to its own thermal reservoir. (c) Single-local-reservoir configuration, where only one atom is directly coupled to a thermal reservoir. (d) Common-reservoir configuration, where both atoms are coupled to the same thermal reservoir.}
\label{setup}
\end{figure}

In this work, we investigate how different system-reservoir coupling configurations affect Gibbs thermalization in a system of two coherently coupled two-level atoms. As illustrated in Fig.~\ref{setup}(a), the atomic system consists of two coherently coupled two-level atoms in the absence of any reservoir. Based on this system, we consider three representative system-reservoir coupling configurations, as shown in Figs.~\ref{setup}(b)--(d): two independent reservoirs, a single local reservoir, and a common reservoir, respectively.

The Hamiltonian of the atomic system is given by
\begin{equation}
H_{S}=\frac{\omega}{2}\left(\sigma_{z}^{(1)}+\sigma_{z}^{(2)}\right)
+\lambda\left(\sigma_{1}^{+}\sigma_{2}^{-}
+\sigma_{1}^{-}\sigma_{2}^{+}\right),
\label{HS}
\end{equation}
where $\omega$ is the transition frequency between the excited state $|e\rangle$ and the ground state $|g\rangle$, and $\lambda$ denotes the interatomic coupling strength. The operators $\sigma_{z}^{(i)}$,
$\sigma_{i}^{+}=|e\rangle_{i}\langle g|$, and
$\sigma_{i}^{-}=|g\rangle_{i}\langle e|$
$(i=1,2)$ are, respectively, the population-inversion, raising, and lowering operators of the $i$th atom.

The Hamiltonian $H_{S}$ can be diagonalized in the eigenbasis of the coupled atomic system as
\begin{equation}
H_{S}=\sum_{i=1}^{4}E_{i}|\varepsilon_{i}\rangle
\langle\varepsilon_{i}|.
\end{equation}
The corresponding eigenenergies and eigenstates are~\cite{JQ2011}
\begin{subequations}
\begin{alignat}{2}
E_{1} &= \omega,
&\qquad |\varepsilon_{1}\rangle &= |ee\rangle, \\
E_{2} &= \lambda,
&|\varepsilon_{2}\rangle
&=\frac{1}{\sqrt{2}}\left(|eg\rangle+|ge\rangle\right),\\
E_{3} &= -\lambda,
&|\varepsilon_{3}\rangle
&=\frac{1}{\sqrt{2}}\left(|ge\rangle-|eg\rangle\right),\\
E_{4} &= -\omega,
&|\varepsilon_{4}\rangle
&= |gg\rangle.
\end{alignat}
\end{subequations}
The eigenstates
$\{|\varepsilon_{1}\rangle,|\varepsilon_{2}\rangle,
|\varepsilon_{3}\rangle,|\varepsilon_{4}\rangle\}$
form an orthonormal basis of the atomic Hilbert space.
For $\omega>\lambda>0$, the eigenenergies are ordered as $E_{1}>E_{2}>E_{3}>E_{4}$.
The transformation from the ordered bare product basis
$\{|ee\rangle,|eg\rangle,|ge\rangle,|gg\rangle\}$
to the ordered eigenbasis is described by the unitary matrix
\begin{equation}
U=
\begin{pmatrix}
1 & 0 & 0 & 0\\
0 & 1/\sqrt{2} & 1/\sqrt{2} & 0\\
0 & -1/\sqrt{2} & 1/\sqrt{2} & 0\\
0 & 0 & 0 & 1
\end{pmatrix},
\end{equation}
such that
\begin{equation}
\bigl( |\varepsilon_1\rangle,\, |\varepsilon_2\rangle,\, |\varepsilon_3\rangle,\, |\varepsilon_4\rangle \bigr)^T
= U \bigl( |ee\rangle,\, |eg\rangle,\, |ge\rangle,\, |gg\rangle \bigr)^T.
\end{equation}
Since $U$ is unitary, $U^{-1}=U^{\dagger}$, and the inverse transformation is
\begin{equation}
\bigl( |ee\rangle,\, |eg\rangle,\, |ge\rangle,\, |gg\rangle \bigr)^T
= U^\dagger \bigl( |\varepsilon_1\rangle,\, |\varepsilon_2\rangle,\, |\varepsilon_3\rangle,\, |\varepsilon_4\rangle \bigr)^T.
\end{equation}

\subsection{Two independent reservoirs}

We first consider the configuration with two independent reservoirs, as illustrated in Fig.~\ref{setup}(b). The Hamiltonian of the two bosonic reservoirs is
\begin{equation}
H_{B}=\sum_{k}\omega_{ak}a_{k}^{\dagger}a_{k}
+\sum_{k}\omega_{bk}b_{k}^{\dagger}b_{k},
\end{equation}
where $a_k$ ($a_k^\dagger$) and $b_k$ ($b_k^\dagger$) denote the annihilation (creation) operators for the $k$th modes of the first and second reservoirs, with frequencies $\omega_{ak}$ and $\omega_{bk}$, respectively. The interaction between each atom and its corresponding reservoir is described by
\begin{equation}
H_{I}=\sum_{k}g_{k}\left(a_{k}^{\dagger}\sigma_{1}^{-}
+a_{k}\sigma_{1}^{+}\right)
+\sum_{k}f_{k}\left(b_{k}^{\dagger}\sigma_{2}^{-}
+b_{k}\sigma_{2}^{+}\right),
\end{equation}
where $g_k$ and $f_k$ are the coupling strengths of the first and second atoms to the corresponding reservoir modes, respectively. Expressing the atomic raising and lowering operators in the eigenbasis of $H_S$, the interaction Hamiltonian becomes
\begin{align}
H_{I}
={}&\sum_{k}\frac{g_{k}}{\sqrt{2}}\left[
\left(A_{1}+B_{1}\right)a_{k}+\mathrm{H.c.}\right]\nonumber\\
&+\sum_{k}\frac{f_{k}}{\sqrt{2}}\left[\left(A_{2}+B_{2}\right)b_{k}
+\mathrm{H.c.}\right].
\end{align}
Here, the transition operators associated with the two frequencies $\omega-\lambda$ and $\omega+\lambda$ are defined as
\begin{subequations}
\begin{align}
A_{1} &= \tau_{12}-\tau_{34}, &
A_{2} &= \tau_{12}+\tau_{34},\\
B_{1} &= \tau_{13}+\tau_{24}, &
B_{2} &= \tau_{24}-\tau_{13},
\end{align}
\end{subequations}
where $A_{1,2}$ and $B_{1,2}$ correspond to the transition frequencies
$\omega-\lambda$ and $\omega+\lambda$, respectively. The operator $\tau_{ij}=|\varepsilon_{i}\rangle\langle\varepsilon_{j}|$
describes a transition from $|\varepsilon_j\rangle$ to
$|\varepsilon_i\rangle$.

To derive the Redfield master equation, we transform to the interaction picture with respect to the free Hamiltonian $H_{0}=H_{S}+H_{B}$. The interaction-picture Hamiltonian is defined by $H_{I}(t)=e^{iH_{0}t}H_{I}e^{-iH_{0}t}$, which yields
\begin{align}
H_{I}(t)
={}&\sum_{k}\frac{g_{k}}{\sqrt{2}}\left[
A_{1}e^{i(\omega-\lambda)t}+B_{1}e^{i(\omega+\lambda)t}
\right]a_{k}e^{-i\omega_{ak}t}\nonumber\\
&+\sum_{k}\frac{f_{k}}{\sqrt{2}}\left[
A_{2}e^{i(\omega-\lambda)t}+B_{2}e^{i(\omega+\lambda)t}\right]
b_{k}e^{-i\omega_{bk}t}\nonumber\\
&+\mathrm{H.c.}
\end{align}
Here, $\omega-\lambda$ and $\omega+\lambda$ are the two  frequencies associated with transitions between the eigenstates of the coupled atomic system.

In the interaction picture, the master equation under the Born-Markov approximation is given by~\cite{HP2002}
\begin{equation}
\frac{d\rho_{I}(t)}{dt}=-\int_{0}^{\infty} d\tau\,
\operatorname{Tr}_{B}\left[H_{I}(t),\left[H_{I}(t-\tau),
\rho_{I}(t)\otimes\rho_{B}\right]\right],
\end{equation}
where $\rho_{I}(t)$ is the reduced density operator of the atomic system in the interaction picture, $\rho_{B}$ denotes the equilibrium thermal state of the reservoirs, and $\mathrm{Tr}_{B}$ represents the partial trace over the reservoir degrees of freedom. Without applying the secular approximation~\cite{SW2015,YH2018,ZW2018}, we obtain the nonsecular Redfield master equation for the reduced atomic state. Transforming back to the Schr\"odinger picture, the master equation takes the form
\begin{equation}
\frac{d\rho}{dt}
=-i[H_{S},\rho]+\sum_{i=1}^{2}\mathcal{D}_{i}[\rho]
+\sum_{i=1}^{2}\mathcal{N}_{i}[\rho],
\label{twobathEQ}
\end{equation}
where $\mathcal{D}_{i}[\rho]$ contains the frequency-diagonal dissipative terms associated with the individual  frequencies, whereas $\mathcal{N}_{i}[\rho]$ describes the nonsecular cross terms coupling transitions with different  frequencies. The latter vanish under the secular approximation. Their explicit expressions are
\begin{align}
\mathcal{D}_{i}[\rho]
={}&\gamma_{i}^{-}\left(2A_{i}\rho A_{i}^{\dagger}
-A_{i}^{\dagger}A_{i}\rho-\rho A_{i}^{\dagger}A_{i}\right)
\nonumber\\
&+\gamma_{i}^{+}\left(2B_{i}\rho B_{i}^{\dagger}
-B_{i}^{\dagger}B_{i}\rho-\rho B_{i}^{\dagger}B_{i}\right)
\nonumber\\
&+\Gamma_{i}^{-}\left(2A_{i}^{\dagger}\rho A_{i}
-A_{i}A_{i}^{\dagger}\rho-\rho A_{i}A_{i}^{\dagger}\right)
\nonumber\\
&+\Gamma_{i}^{+}\left(2B_{i}^{\dagger}\rho B_{i}
-B_{i}B_{i}^{\dagger}\rho-\rho B_{i}B_{i}^{\dagger}\right),
\end{align}
and
\begin{align}
\mathcal{N}_{i}[\rho]
={}&\gamma_{i}^{-}\left(B_{i}\rho A_{i}^{\dagger}
+A_{i}\rho B_{i}^{\dagger}-B_{i}^{\dagger}A_{i}\rho
-\rho A_{i}^{\dagger}B_{i}\right)\nonumber\\
&+\gamma_{i}^{+}\left(A_{i}\rho B_{i}^{\dagger}
+B_{i}\rho A_{i}^{\dagger}-A_{i}^{\dagger}B_{i}\rho
-\rho B_{i}^{\dagger}A_{i}\right)\nonumber\\
&+\Gamma_{i}^{-}\left(B_{i}^{\dagger}\rho A_{i}
+A_{i}^{\dagger}\rho B_{i}-B_{i}A_{i}^{\dagger}\rho
-\rho A_{i}B_{i}^{\dagger}\right)\nonumber\\
&+\Gamma_{i}^{+}\left(A_{i}^{\dagger}\rho B_{i}
+B_{i}^{\dagger}\rho A_{i}-A_{i}B_{i}^{\dagger}\rho
-\rho B_{i}A_{i}^{\dagger}\right).
\end{align}
The corresponding transition rates are
\begin{subequations}
\begin{align}
\gamma_{i}^{\pm}&=\frac{1}{2}J_{i}(\omega\pm\lambda)
n_{i}(\omega\pm\lambda),\\
\Gamma_{i}^{\pm}
&=\frac{1}{2}J_{i}(\omega\pm\lambda)
\left[n_{i}(\omega\pm\lambda)+1\right].
\end{align}
\end{subequations}
Here, the spectral densities of the two independent reservoirs are defined as~\cite{AJ1987}
\begin{subequations}
\begin{align}
J_{1}(\omega\pm\lambda)&=\pi\sum_{k}g_{k}^{2}
\delta(\omega\pm\lambda-\omega_{ak}), \\
J_{2}(\omega\pm\lambda)
&=\pi\sum_{k}f_{k}^{2}\delta(\omega\pm\lambda-\omega_{bk}),
\end{align}
\end{subequations}
respectively. These spectral densities characterize the
frequency-dependent coupling of each atom to its corresponding reservoir. For a bosonic reservoir in thermal equilibrium, $n_{i}(\omega\pm\lambda)$ denotes the mean occupation number of the reservoir modes at the transition frequency $\omega\pm\lambda$ and is given by the Bose-Einstein distribution
\begin{equation}
n_{i}(\omega\pm\lambda)=
\frac{1}{\exp\left[(\omega\pm\lambda)/T_{i}\right]-1},
\end{equation}
where $T_{i}$ is the temperature of the $i$th reservoir and we have set $k_{\mathrm{B}}=1$.
Note that, in deriving the master equation in  Eq.~(\ref{twobathEQ}) and the master equations for the subsequent two configurations, we neglect the frequency-shift terms.  These terms only renormalize the atomic transition frequencies and do not affect the dissipative dynamics or the stationary-state properties.
For our numerical calculations, we adopt a flat symmetric spectral density satisfying $J_i(\omega-\lambda)=J_i(\omega+\lambda)$.

\subsection{Single local reservoir}

We next consider the single-local-reservoir configuration illustrated in Fig.~\ref{setup}(c), in which only the first atom is directly coupled to a thermal reservoir. The reservoir Hamiltonian is
\begin{equation}
H_{B}=\sum_{k}\omega_{ak}a_{k}^{\dagger}a_{k},
\end{equation}
and the corresponding atom-reservoir interaction Hamiltonian is
\begin{equation}
H_{I}=\sum_{k}g_{k}\left(a_{k}^{\dagger}\sigma_{1}^{-}
+a_{k}\sigma_{1}^{+}\right).
\end{equation}

Expressing the atomic transition operators in the eigenbasis of $H_S$ and transforming to the interaction picture, we obtain
\begin{equation}
H_{I}(t)=\sum_{k}\frac{g_{k}}{\sqrt{2}}
\left[A e^{i(\omega-\lambda)t}+B e^{i(\omega+\lambda)t}\right]
a_{k}e^{-i\omega_{ak}t}+\mathrm{H.c.},
\end{equation}
where
\begin{subequations}
\begin{align}
A &= \tau_{12}-\tau_{34},\\
B &= \tau_{13}+\tau_{24}.
\end{align}
\end{subequations}
Following the same nonsecular Redfield procedure as in the
two-independent-reservoir case and transforming back to the Schr\"odinger picture, we obtain
\begin{equation}
\frac{d\rho}{dt}=-i[H_{S},\rho]+\mathcal{S}[\rho]+\mathcal{M}[\rho],
\label{onebathEQ}
\end{equation}
where $\mathcal{S}[\rho]$ contains the frequency-diagonal dissipative terms, whereas $\mathcal{M}[\rho]$ describes the nonsecular cross terms. Their explicit forms are
\begin{align}
\mathcal{S}[\rho]
={}&\gamma^{-}\left(2A\rho A^{\dagger}-A^{\dagger}A\rho
-\rho A^{\dagger}A\right)\nonumber\\
&+\gamma^{+}\left(2B\rho B^{\dagger}-B^{\dagger}B\rho
-\rho B^{\dagger}B\right)\nonumber\\
&+\Gamma^{-}\left(2A^{\dagger}\rho A-AA^{\dagger}\rho
-\rho AA^{\dagger}\right)\nonumber\\
&+\Gamma^{+}\left(2B^{\dagger}\rho B-BB^{\dagger}\rho
-\rho BB^{\dagger}\right),
\end{align}
and
\begin{align}
\mathcal{M}[\rho]
={}&\gamma^{-}\left(B\rho A^{\dagger}+A\rho B^{\dagger}
-B^{\dagger}A\rho-\rho A^{\dagger}B\right)\nonumber\\
&+\gamma^{+}\left(A\rho B^{\dagger}+B\rho A^{\dagger}
-A^{\dagger}B\rho-\rho B^{\dagger}A\right)\nonumber\\
&+\Gamma^{-}\left(B^{\dagger}\rho A+A^{\dagger}\rho B
-BA^{\dagger}\rho-\rho AB^{\dagger}\right)\nonumber\\
&+\Gamma^{+}\left(A^{\dagger}\rho B+B^{\dagger}\rho A
-AB^{\dagger}\rho-\rho BA^{\dagger}\right).
\end{align}
The coefficients $\gamma^{\pm}$ and $\Gamma^{\pm}$ have the same forms as those introduced for the two-independent-reservoir configuration, with the spectral density and temperature corresponding to the single reservoir.

\subsection{Common reservoir}

We finally consider the common-reservoir configuration illustrated in Fig.~\ref{setup}(d). The reservoir Hamiltonian is
\begin{equation}
H_{B}=\sum_{k}\omega_{k}d_{k}^{\dagger}d_{k},
\end{equation}
where $d_k$ ($d_k^\dagger$) denotes the annihilation (creation) operator of the $k$th reservoir mode with frequency $\omega_k$. Assuming equal coupling strengths for the two atoms, the atom-reservoir interaction Hamiltonian is
\begin{equation}
H_{I}
=\sum_{k}h_{k}\left[d_{k}^{\dagger}
\left(\sigma_{1}^{-}+\sigma_{2}^{-}\right)
+d_{k}\left(\sigma_{1}^{+}+\sigma_{2}^{+}\right)\right],
\end{equation}
where $h_k$ is the coupling strength between each atom and the $k$th reservoir mode.

Expressing the atomic operators in the eigenbasis of $H_S$ and transforming to the interaction picture, we obtain
\begin{align}
H_{I}(t)
={}&\sum_{k}\sqrt{2}h_{k}\left[\tau_{12}e^{i(\omega-\lambda)t}
+\tau_{24}e^{i(\omega+\lambda)t}\right]d_{k}e^{-i\omega_{k}t}\nonumber\\
&+\mathrm{H.c.}
\end{align}
Notably, the antisymmetric eigenstate $|\varepsilon_{3}\rangle$ does not appear in the interaction Hamiltonian and is therefore decoupled from the common reservoir. Following the same nonsecular Redfield procedure as for the preceding two configurations and transforming back to the Schr\"odinger picture, we obtain
\begin{equation}
\frac{d\rho}{dt}
=-i[H_{S},\rho]+\mathcal{O}[\rho]+\mathcal{Q}[\rho],
\label{commonbathEQ}
\end{equation}
where $\mathcal{O}[\rho]$ contains the frequency-diagonal dissipative terms,
\begin{align}
\mathcal{O}[\rho]
={}&\gamma^{-}\left(2\tau_{12}\rho\tau_{21}-\tau_{22}\rho
-\rho\tau_{22}\right)\nonumber\\
&+\gamma^{+}\left(2\tau_{24}\rho\tau_{42}-\tau_{44}\rho
-\rho\tau_{44}\right)\nonumber\\
&+\Gamma^{-}\left(2\tau_{21}\rho\tau_{12}-\tau_{11}\rho
-\rho\tau_{11}\right)\nonumber\\
&+\Gamma^{+}\left(2\tau_{42}\rho\tau_{24}-
\tau_{22}\rho-\rho\tau_{22}\right),
\label{commonbathEQ1}
\end{align}
and $\mathcal{Q}[\rho]$ describes the nonsecular cross terms,
\begin{align}
\mathcal{Q}[\rho]
={}&\left(\gamma^{-}+\gamma^{+}\right)
\left(\tau_{24}\rho\tau_{21}
+\tau_{12}\rho\tau_{42}\right)\nonumber\\
&+\left(\Gamma^{-}+\Gamma^{+}\right)
\left(\tau_{42}\rho\tau_{12}+\tau_{21}\rho\tau_{24}\right).
\label{commonbathEQ2}
\end{align}
The corresponding transition rates are
\begin{subequations}
\begin{align}
\gamma^{\pm}
&=2J(\omega\pm\lambda)n(\omega\pm\lambda),\\
\Gamma^{\pm}
&=2J(\omega\pm\lambda)\left[n(\omega\pm\lambda)+1\right],
\end{align}
\end{subequations}
where  $J(\omega\pm\lambda)$ and  $n(\omega\pm\lambda)$ have the same forms for the two-independent-reservoir configurations.

Having derived the full Redfield master equations for the three reservoir configurations, we now analyze their steady-state properties. Although the Redfield equation is trace preserving, the nonsecular generator is generally
not of Lindblad form and therefore does not guarantee complete positivity over the entire transient evolution~\cite{AI2009,JJ2015,HZ1980,AG1957}. Outside its regime of validity, it may consequently produce unphysical density operators with slightly negative populations or eigenvalues. In the present work, all reservoirs are maintained in thermal equilibrium,
and the system-reservoir couplings are restricted to the weak-coupling regime in which the Born-Markov approximation remains valid.  Within this parameter setting, certain initial states yield small negative eigenvalues in the early-time transient dynamics, which represent approximation artifacts of the nonsecular Redfield equation.  For our steady-state analysis, by contrast, nonsecular terms do not generate unphysical stationary solutions~\cite{WZ2019,AT2021,SB2025}. Their effect on long-time populations vanishes exactly for the symmetric common-reservoir setup and remains negligible for the independent- and single-local-reservoir configurations. The resulting steady-state density matrices are Hermitian, normalized, and positive semidefinite. These observations justify the use of the nonsecular Redfield equation in our steady-state analysis.

\section{Gibbs thermalization in the two-independent-reservoir and single-local-reservoir configurations}
\label{Gibbs}

\begin{figure}
\begin{centering}
\includegraphics[width=0.48\columnwidth]{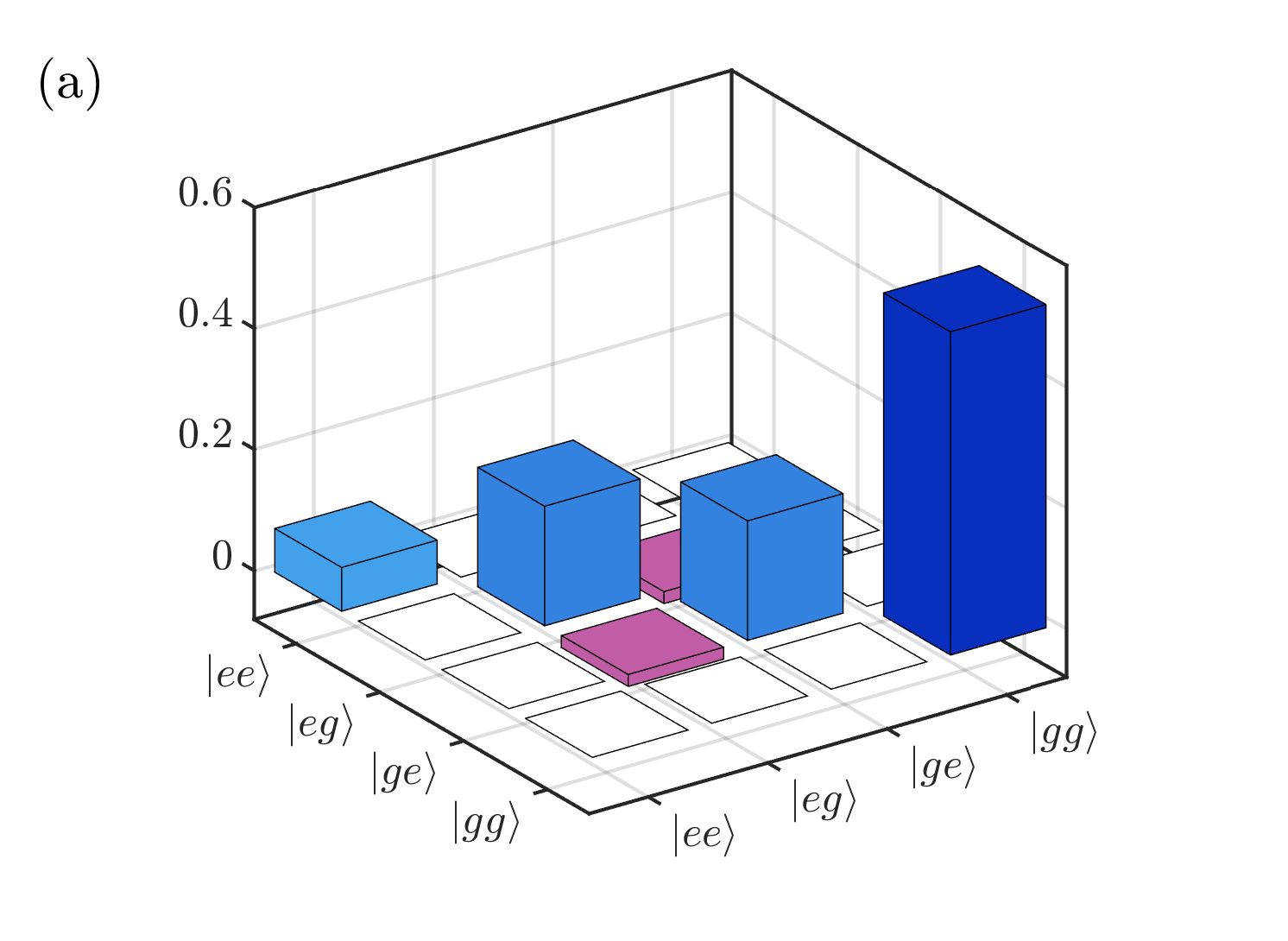}
\includegraphics[width=0.48\columnwidth]{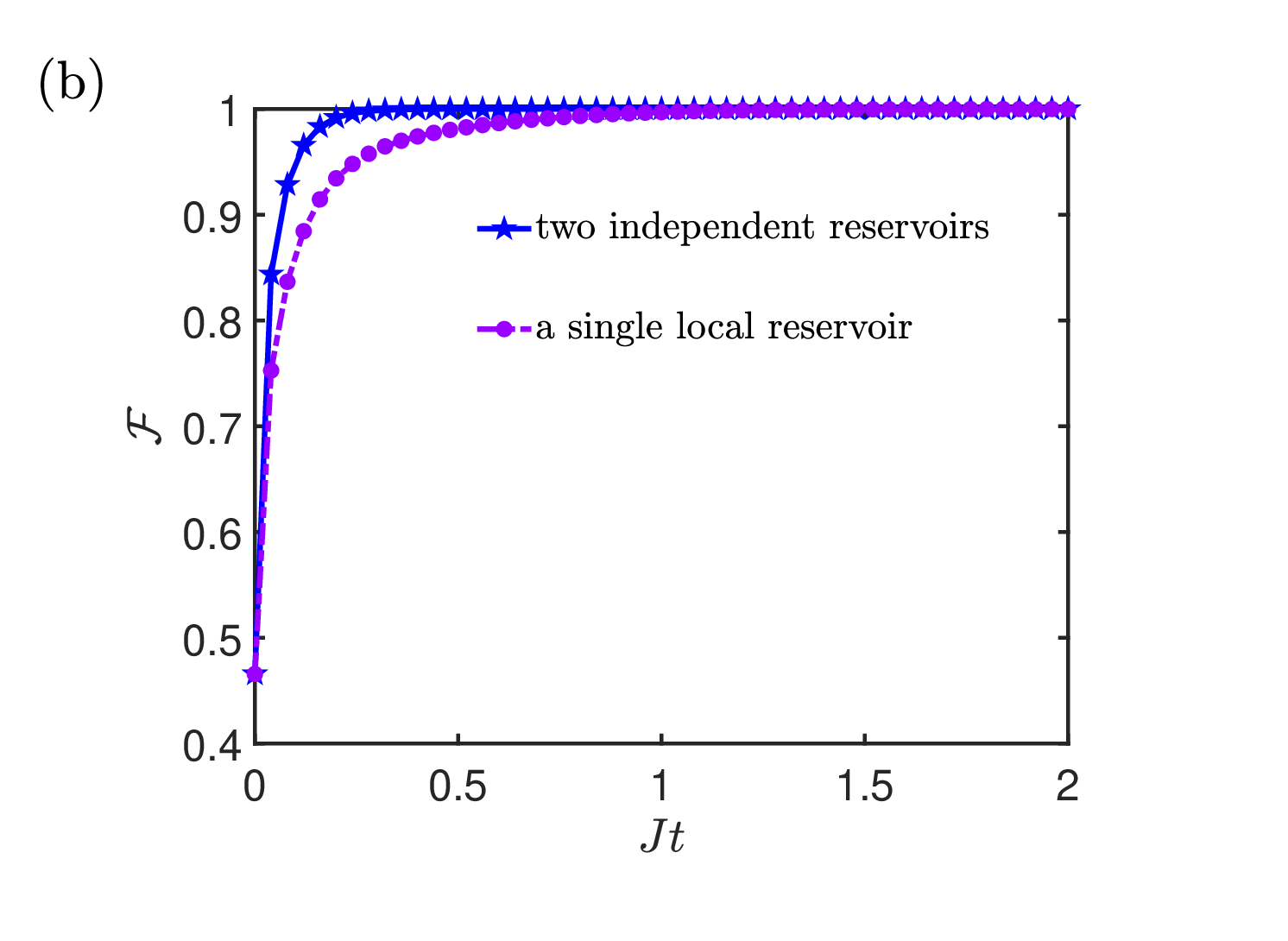}
\par\end{centering}
\caption{(a) Density-matrix bar plots of the canonical Gibbs state $\rho_{\mathrm{G}}$ and the steady states obtained from Eq.~(\ref{twobathEQ}) for the two-independent-reservoir configuration and Eq.~(\ref{onebathEQ}) for the single-local-reservoir configuration. (b) Time evolution of the fidelity between the instantaneous state $\rho(t)$ obtained from Eqs.~(\ref{twobathEQ}) and~(\ref{onebathEQ}) and the canonical Gibbs state $\rho_{\mathrm{G}}$.
The initial state is $|\psi(0)\rangle
=(1/\sqrt{2})\left(|ge\rangle-|eg\rangle\right)$.
The parameters are $J_{1}=J_{2}=J$, $\lambda=2J$, $\omega=20J$, and $T=20J$.}
\label{Tomography}
\end{figure}

We begin by examining thermalization in the two-independent-reservoir and single-local-reservoir configurations. In the tomographic plot Fig.~\ref{Tomography}(a), each bar gives the real parts of the matrix element
$\rho_{mn}=\langle m|\rho|n\rangle$ in the bare product basis $\{|ee\rangle,|eg\rangle,|ge\rangle,|gg\rangle\}$, including both the diagonal populations and off-diagonal coherences. Here, the canonical Gibbs state $\rho_{\mathrm{G}}$ and the long-time stationary states obtained from the Redfield master equations for the two-independent-reservoir configuration, Eq.~(\ref{twobathEQ}), and the single-local-reservoir configuration, Eq.~(\ref{onebathEQ}) gives an exactly same result.

For two independent reservoirs at the same temperature, each atom undergoes thermal relaxation through its own dissipative channel, and the combined system relaxes to the Gibbs state associated with $H_S$. In the single-local-reservoir configuration, only one atom is directly coupled to the environment. Nevertheless, the coherent interatomic interaction enables energy exchange between the two atoms, allowing the entire coupled system to thermalize to the temperature of the reservoir.

Although the two coupling configurations lead to the same steady state, their transient relaxation dynamics differ significantly. To characterize this difference, we examine the time evolution of the fidelity $\mathcal{F}$ between the instantaneous state $\rho(t)$ and the canonical Gibbs state $\rho_G$, as shown in Fig.~\ref{Tomography}(b). The fidelity is defined as
\begin{equation}
\mathcal{F}\bigl(\rho(t),\rho_{\mathrm{G}}\bigr)
=\operatorname{Tr}\sqrt{\sqrt{\rho_{\mathrm{G}}}\,
\rho(t)\,\sqrt{\rho_{\mathrm{G}}}}.
\label{fidelity}
\end{equation}
The blue and purple curves correspond to the two-independent-reservoir and single-local-reservoir configurations, respectively. The former approaches
unit fidelity on a shorter timescale, indicating a faster relaxation toward the Gibbs state. This difference stems from distinct energy transport pathways for thermalization. In the two-independent-reservoir configuration, each atom is directly coupled to its own thermal reservoir, such that both atoms can exchange energy with the environment directly. By contrast, in the single-local-reservoir configuration, only one atom interacts with the environment, and the second atom achieves thermal relaxation indirectly via coherent interatomic coupling. The requirement for interatomic energy mediation yields a slower overall thermalization process.

\section{Coexisting steady states in the common-reservoir configuration}

\label{Bistable}
\subsection{Analytical expressions for the coexisting steady states}

\begin{figure}
\centering
\includegraphics[width=0.48\columnwidth]{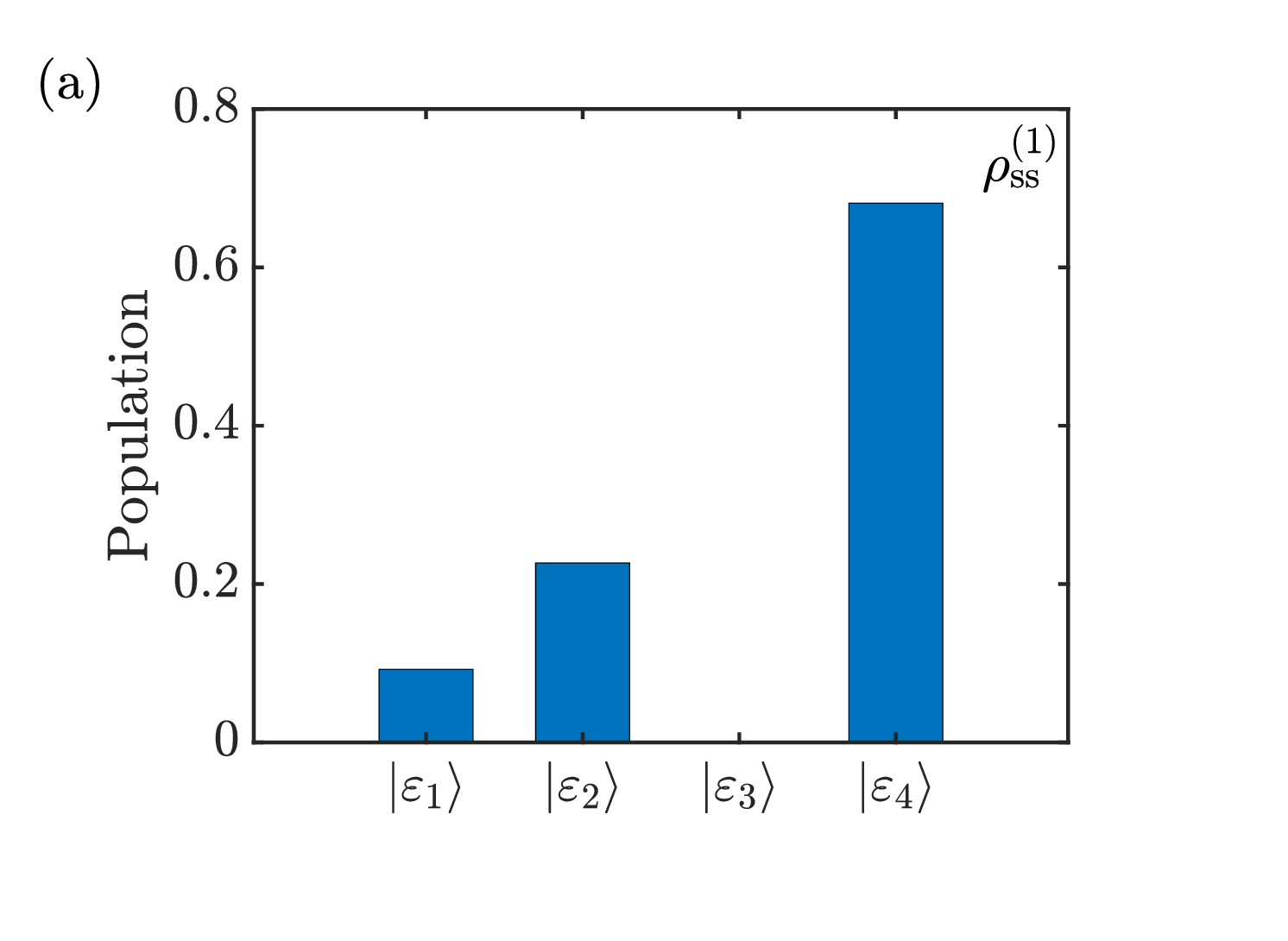}
\includegraphics[width=0.48\columnwidth]{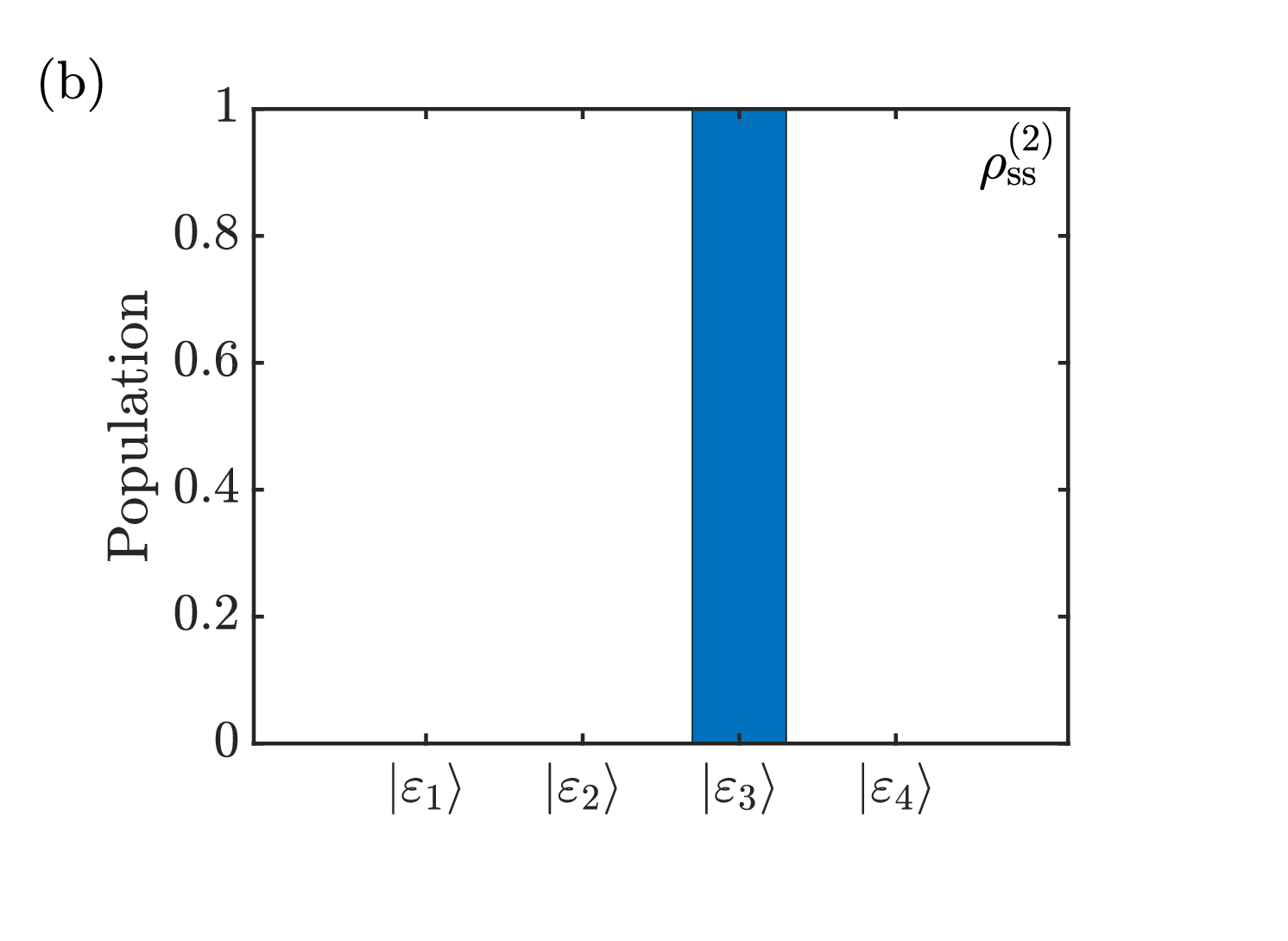}
\caption{Diagonal populations of the two  stationary states in the common-reservoir configuration, shown in the eigenstate basis $\{|\varepsilon_i\rangle\}$ and obtained from Eq.~(\ref{commonbathEQ}). The parameters are set as $J_{1}=J_{2}=J$, $\lambda=2J$, $\omega=20J$, and $T=20J$}.
\label{commonbath}
\end{figure}

We now turn to the common-reservoir configuration. By directly solving the Redfield master equation in Eq.~(\ref{commonbathEQ}) under the stationary condition $\dot{\rho}=0$, we obtain two linearly independent stationary states, which are denoted by
$\rho_{\mathrm{ss}}^{(1)}$, $\rho_{\mathrm{ss}}^{(2)}$.  Their diagonal populations, presented in Figs.~\ref{commonbath}(a) and~\ref{commonbath}(b), respectively, are plotted in the eigenbasis of the atomic Hamiltonian $H_S$.
Neither stationary state coincides with the canonical Gibbs state of the full atomic system. To gain further insight into the origin and structure of these stationary states, we derive their analytical expressions below.

In the eigenbasis of $H_S$, the evolution equations derived from Eqs.~(\ref{commonbathEQ})--(\ref{commonbathEQ2}) separate into those for the populations and coherences. Defining
$\rho_{ij}=\langle\varepsilon_i|\rho|\varepsilon_j\rangle$, the populations obey
\begin{subequations}
\begin{align}
\dot{\rho}_{11}&=-2\Gamma^{-}\rho_{11}+2\gamma^{-}\rho_{22},\\
\dot{\rho}_{22}&=2\Gamma^{-}\rho_{11}-2\left(\gamma^{-}+
\Gamma^{+}\right)\rho_{22}+2\gamma^{+}\rho_{44},\\
\dot{\rho}_{33}&=0,\label{rho33}\\
\dot{\rho}_{44}&=2\Gamma^{+}\rho_{22}-2\gamma^{+}\rho_{44}.
\end{align}
\end{subequations}
The independent coherence equations are
\begin{subequations}
\begin{align}
\dot{\rho}_{12}
={}&-\left[i(E_{1}-E_{2})+\gamma^{-}+\Gamma^{-}
+\Gamma^{+}\right]\rho_{12} \nonumber \\
&+\left(\gamma^{-}+\gamma^{+}\right)\rho_{24},\\
\dot{\rho}_{13}={}&-\left[i(E_{1}-E_{3})+\Gamma^{-}\right]\rho_{13},
\\
\dot{\rho}_{14}
={}&-\left[i(E_{1}-E_{4})+\Gamma^{-}+\gamma^{+}\right]\rho_{14},
\\
\dot{\rho}_{23}
={}&-\left[i(E_{2}-E_{3})+\gamma^{-}+\Gamma^{+}\right]\rho_{23},
\\
\dot{\rho}_{24}
={}&-\left[
i(E_{2}-E_{4})+\gamma^{-}+\gamma^{+}+\Gamma^{+}\right]\rho_{24} \nonumber \\
&+\left(\Gamma^{-}+\Gamma^{+}\right)\rho_{12},\\
\dot{\rho}_{34}
={}&-\left[i(E_{3}-E_{4})+\gamma^{+}\right]\rho_{34}.
\end{align}
\end{subequations}
The stationary states are obtained by setting $\dot{\rho}=0$. In particular, Eq.~(\ref{rho33}) shows that the population $\rho_{33}$ is conserved and remains dynamically decoupled from $\rho_{11}$, $\rho_{22}$, and $\rho_{44}$.
The remaining stationary-state equations uniquely fix the relative populations among $\rho_{11}$, $\rho_{22}$, and $\rho_{44}$, while $\rho_{33}$ is free from these constraints and supplies a second independent stationary solution. Consequently, the linear solution space of $\dot{\rho}=0$ is two-dimensional.
A convenient choice for the first  stationary state is obtained by setting $\rho_{33}=0$. Its nonzero diagonal elements are
\begin{subequations}
\begin{align}
\rho_{11}^{(1)}
&=\frac{\gamma^{+}\gamma^{-}}{\gamma^{+}\gamma^{-}
+\Gamma^{-}\left(\Gamma^{+}+\gamma^{+}\right)},\\
\rho_{22}^{(1)}
&=\frac{\gamma^{+}\Gamma^{-}}{\gamma^{+}\gamma^{-}
+\Gamma^{-}\left(\Gamma^{+}+\gamma^{+}\right)},\\
\rho_{44}^{(1)}
&=\frac{\Gamma^{+}\Gamma^{-}}{\gamma^{+}\gamma^{-}
+\Gamma^{-}\left(\Gamma^{+}+\gamma^{+}\right)},
\end{align}
\end{subequations}
while all off-diagonal elements vanish,
\begin{equation}
\rho_{12}^{(1)}=\rho_{13}^{(1)}=\rho_{14}^{(1)}
=\rho_{23}^{(1)}=\rho_{24}^{(1)}=\rho_{34}^{(1)}=0.
\end{equation}
This stationary state can therefore be written as
\begin{equation}
\rho_{\mathrm{ss}}^{(1)}
=\rho_{11}^{(1)}|\varepsilon_{1}\rangle\langle\varepsilon_{1}|
+\rho_{22}^{(1)}|\varepsilon_{2}\rangle\langle\varepsilon_{2}|
+\rho_{44}^{(1)}|\varepsilon_{4}\rangle\langle\varepsilon_{4}|.
\label{eq:38}
\end{equation}
We further verify that $\rho_{\mathrm{ss}}^{(1)}$ is the Gibbs   state of the
three-level invariant subspace spanned by $\{|\varepsilon_1\rangle,|\varepsilon_2\rangle,|\varepsilon_4\rangle\}$.
The antisymmetric eigenstate $|\varepsilon_{3}\rangle$ is decoupled from the common reservoir and therefore does not participate in thermal energy exchange. Consequently, the reservoir thermalizes only the remaining three-level subspace~\cite{AM2025,MV2015}.
The second  stationary state is the decoupled eigenstate
\begin{equation}
\rho_{\mathrm{ss}}^{(2)}=
|\varepsilon_{3}\rangle\langle\varepsilon_{3}|,
\label{eq:39}
\end{equation}
for which $\rho_{33}^{(2)}=1$ and all other matrix elements vanish. These two linearly independent states span the stationary-state subspace of the common-reservoir configuration.

The coexistence of multiple steady states originates from the dark-state nature of the antisymmetric eigenstate
$|\varepsilon_{3}\rangle=(1/\sqrt{2})
\left(|ge\rangle-|eg\rangle\right).$
For equal coupling strengths to a common reservoir, the collective atomic operators satisfy
\begin{equation}
\left(\sigma_{1}^{-}+\sigma_{2}^{-}\right)|\varepsilon_{3}\rangle
=0,
\qquad
\left(\sigma_{1}^{+}+\sigma_{2}^{+}\right)|\varepsilon_{3}\rangle
=0.
\end{equation}
Consequently, the atom-reservoir interaction Hamiltonian annihilates this state,
\begin{equation}
H_{I}\left(|\varepsilon_{3}\rangle\otimes|\psi_{B}\rangle\right)
=0
\end{equation}
for an arbitrary reservoir state $|\psi_{B}\rangle$. The state $|\varepsilon_{3}\rangle$ is therefore completely decoupled from the common reservoir and cannot exchange energy with the bath modes. It spans a separate invariant, decoherence-free subspace whose population is conserved throughout the evolution. In the symmetric common-reservoir setup, the Gibbs state remains a stationary solution, yet the dark-state subspace prevents all initial states from converging toward it.

\subsection{Liouvillian spectral origin of multiple steady states}

Since the Redfield master equation is linear in the density operator $\rho(t)$, it can be written in the compact superoperator form
\begin{equation}
\dot{\rho}(t)=\mathcal{L}\rho(t),
\end{equation}
where $\mathcal{L}$ denotes the Liouvillian superoperator~\cite{HJ1999}.
The eigenspectrum of $\mathcal{L}$ determines both the transient relaxation dynamics and the structure of the steady-state subspace. The corresponding eigenvalue equation is
\begin{equation}
\mathcal{L}R_{n}=\lambda_{n}R_{n},
\end{equation}
where the real part of $\lambda_{n}$ determines the decay rate of the associated dynamical mode.

For trace-preserving dynamics, the superoperator $\mathcal{L}$  possesses at least one zero eigenvalue. The right eigenvectors associated with these zero eigenvalues span the stationary subspace, within which a steady-state density matrix satisfying $\mathcal{L}\rho_{\mathrm{ss}}=0$ can be constructed~\cite{AR2012}.
We order the Liouvillian eigenvalues according to the absolute values of their real parts as

\begin{equation}
\left|\operatorname{Re}\lambda_{0}\right|
\leq
\left|\operatorname{Re}\lambda_{1}\right|
\leq\cdots\leq
\left|\operatorname{Re}\lambda_{n}\right|,
\quad
\lambda_{0}=0.
\end{equation}

The Liouvillian gap is then defined as
\begin{equation}
\Delta_{\mathcal{L}}=\left|\operatorname{Re}\lambda_{1}\right|,
\end{equation}
namely, the smallest absolute value of the real part after excluding one stationary eigenvalue.
If the zero eigenvalue becomes degenerate,  $\mathcal{L}$  admits multiple linearly independent stationary states~\cite{FM2018}, and consequently the Liouvillian gap closes, i.e., $\Delta_{\mathcal{L}}=0$.
We note that $\Delta_{\mathcal{L}}=0$ can also originate from purely imaginary eigenvalues corresponding to persistent oscillatory modes, which are distinct from stationary states.

We analyze the eigenspectrum of the superoperator $\mathcal{L}$ for the common-reservoir configuration. Its spectrum contains two zero eigenvalues, indicating that there are two linearly independent stationary states.
We extract the right zero eigenvectors of the Liouvillian and convert them into stationary density matrices. The resulting matrices correspond exactly to Eqs.~(\ref{eq:38}) and (\ref{eq:39}), which are the direct solutions to the stationarity condition $\dot{\rho}=0$.  The two approaches are  mathematically equivalent for determining the steady-state solutions. Nevertheless, Liouvillian spectral analysis further provides the full dynamical information, including the set of transient eigenvalues and their decay rates.

\begin{figure}
\begin{centering}
\includegraphics[width=0.9\columnwidth]{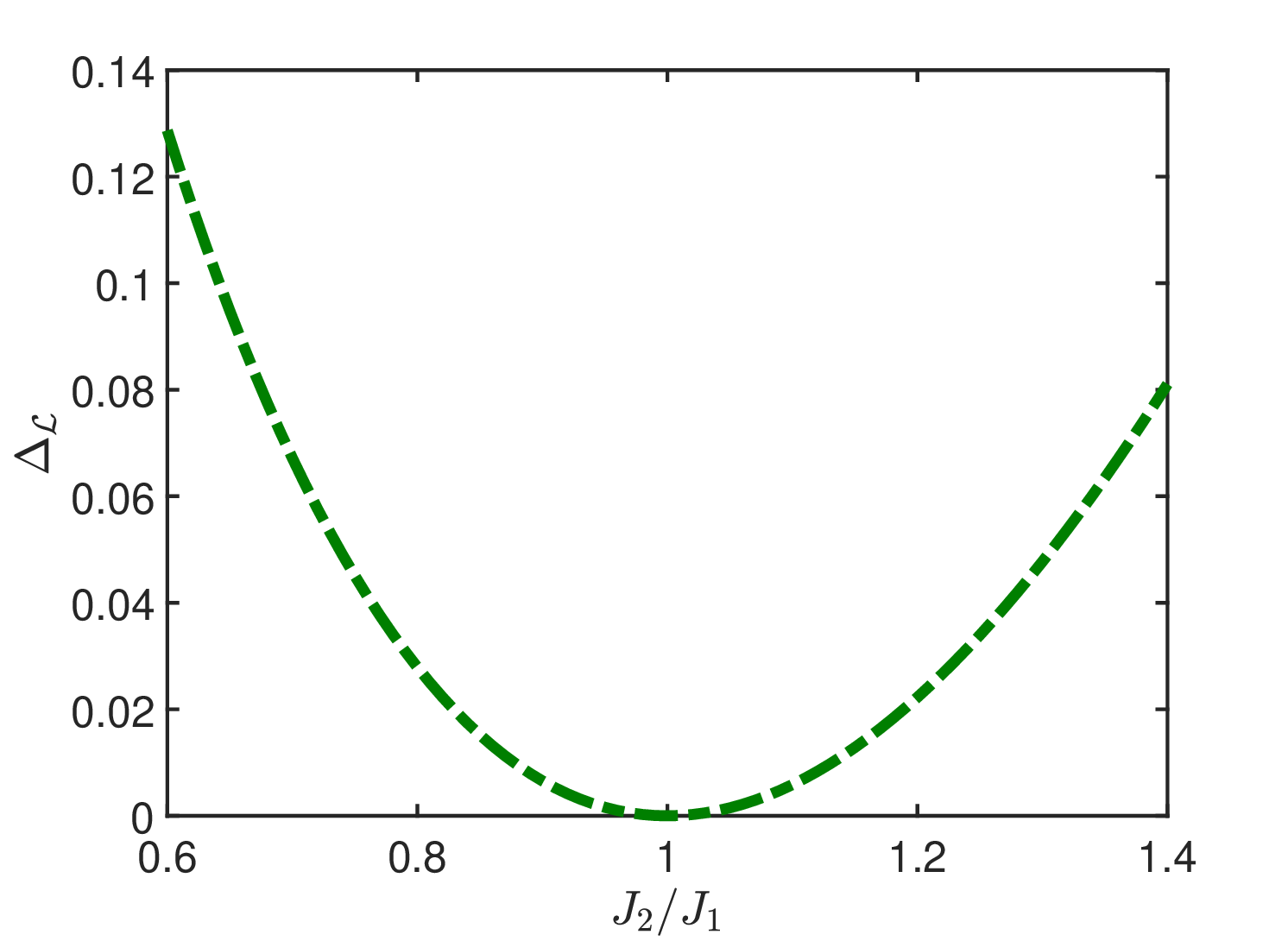}
\par\end{centering}
\caption{Liouvillian gap as a function of the atom-reservoir coupling ratio $J_{2}/J_{1}$ in the common-reservoir configuration. The remaining parameters are $J_{1}=J$, $\lambda=2J$, $\omega=20J$, and $T=20J$.}
\label{gap}
\end{figure}

For the common-reservoir configuration with unequal atom-reservoir coupling strengths, we adopt the coupling form
$H_I=\sum_k \big[h_{1k}d_k^\dagger\sigma_1^-+h_{2k}d_k^\dagger\sigma_2^-\big]+\text{H.c.}$.
The associated Redfield master equation is derived  from this interaction Hamiltonian. In addition to the individual spectral densities $J_i(\omega\pm\lambda)=\pi\sum_kh_{ik}^2\delta(\omega\pm\lambda-\omega_k)$, it involves the cross spectral density $J_{12}(\omega\pm\lambda)=\sqrt{J_1(\omega\pm\lambda)J_2(\omega\pm\lambda)}$. We do not reproduce the lengthy asymmetric master equation here. Tuning the relative atom-reservoir coupling strength $J_{2}/J_{1}$ renders the canonical Gibbs state the unique globally attracting steady state.
Fig.~\ref{gap} shows the Liouvillian gap as a function of this coupling ratio. At the symmetric point $J_{2}/J_{1}=1$, the gap closes because the antisymmetric atomic state becomes completely decoupled from the reservoir, giving rise to a multidimensional steady-state subspace. By contrast, for any asymmetric coupling, $J_{2}/J_{1}\neq 1$, the Liouvillian gap becomes finite. The stationary-state degeneracy is consequently lifted, and the system relaxes to a unique steady state.

Under symmetric coupling, the antisymmetric state is annihilated simultaneously by the collective raising and lowering operators and constitutes an eigenstate of the system Hamiltonian $H_S$. Asymmetric coupling breaks this common invariant subspace associated with the collective dissipation channels, so that population in the dark state is no longer conserved.
 This destroys the stationary-state degeneracy and leaves the canonical Gibbs state as the unique steady state.

\subsection{Convex decomposition of asymptotic steady states}

\begin{figure}
\begin{centering}
\includegraphics[width=0.9\columnwidth]{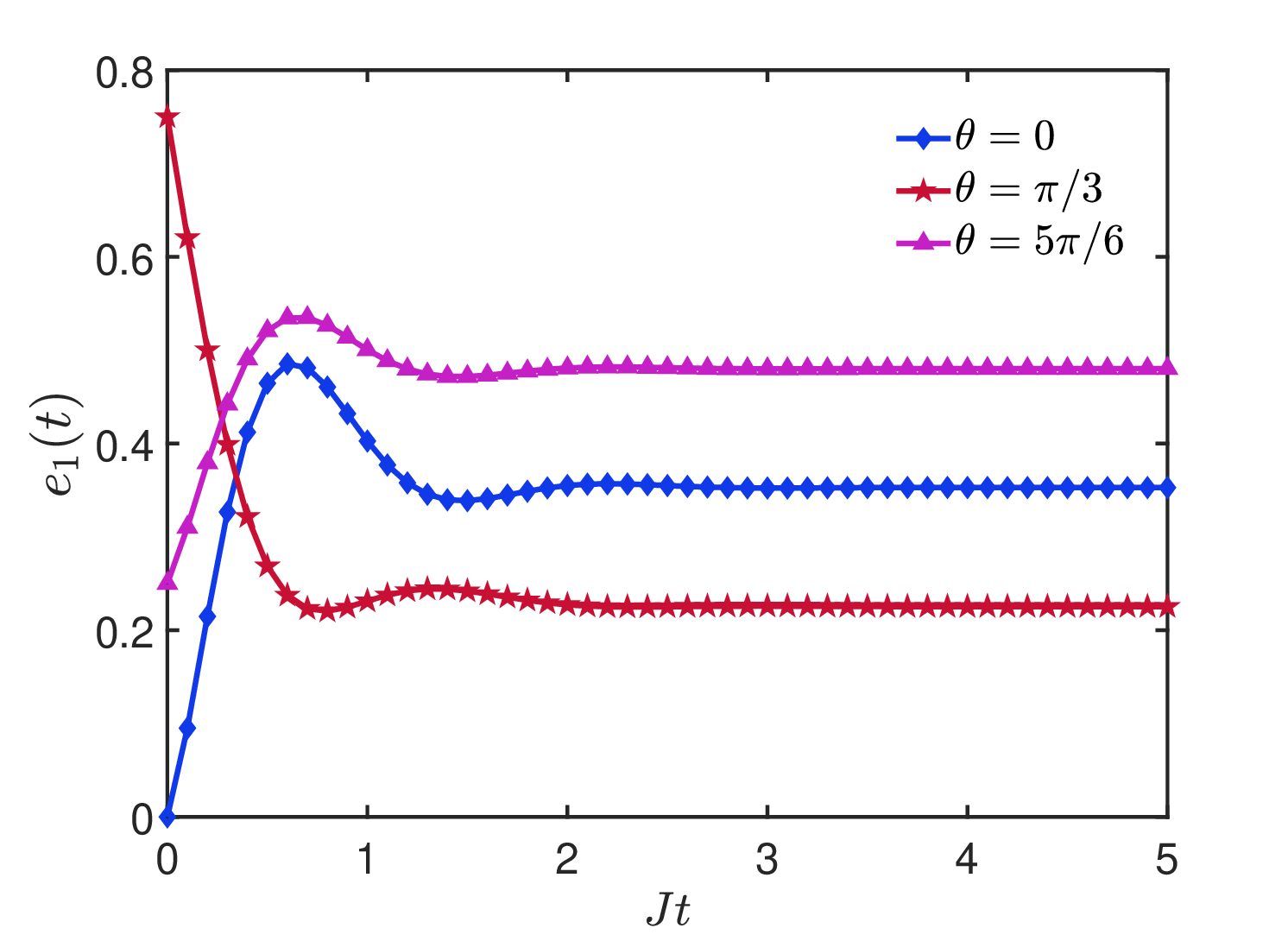}
\par\end{centering}
\caption{Time evolution of the excited-state population $e_{1}(t)$ of the first atom for the initial states $|\psi(0)\rangle=\sin\theta\,|eg\rangle+\cos\theta\,|ge\rangle$, with $\theta=0$, $\pi/3$, and $5\pi/6$. The parameters are $J_{1}=J_{2}=J$, $\lambda=2J$, $\omega=20J$, and $T=20J$.}
\label{evolution}
\end{figure}

The existence of two linearly independent stationary states suggests that the asymptotic state of the atomic system is not unique but depends on its initial condition. To illustrate this dependence, we investigate the time evolution of the excited-state population of the first atom, $e_1(t)=\mathrm{Tr}[|e\rangle_1\langle e|U^\dagger\rho(t)U]$, for different initial states $|\psi(0)\rangle=\sin\theta|eg\rangle+\cos\theta|ge\rangle$. The corresponding results are shown in
Fig.~\ref{evolution}, where each
colored curve represents a different initial state. In all cases, the population exhibits damped oscillations during the transient evolution and eventually approaches a constant value. However, the asymptotic populations differ among the three initial states. These results demonstrate that the accessible steady states are not limited to the two stationary states identified above. Instead, the long-time population varies continuously with the initial state, reflecting the continuous family of stationary states spanned by convex combinations of the two  steady states.

The dependence of the asymptotic state on the initial condition can be understood from the decomposition of the atomic Hilbert space into two dynamically invariant subspaces,
$\mathcal{H}=\mathcal{H}_{1}\oplus\mathcal{H}_{2},$
where
$\mathcal{H}_{1}=\operatorname{span}\left\{|\varepsilon_{1}\rangle,
|\varepsilon_{2}\rangle,|\varepsilon_{4}\rangle\right\},$
$\mathcal{H}_{2}=\operatorname{span}\left\{|\varepsilon_{3}\rangle
\right\}.$
Because $\dot{\rho}_{33}=0$, no population transfer occurs between $\mathcal{H}_{1}$ and $\mathcal{H}_{2}$. The population contained in each subspace is therefore conserved and determined entirely by the initial state. The corresponding orthogonal projectors are
\begin{subequations}
\begin{align}
P_{1}&=|\varepsilon_{1}\rangle\langle\varepsilon_{1}|
+|\varepsilon_{2}\rangle\langle\varepsilon_{2}|
+|\varepsilon_{4}\rangle\langle\varepsilon_{4}|,\\
P_{2}&=|\varepsilon_{3}\rangle\langle\varepsilon_{3}|,
\end{align}
\end{subequations}
which satisfy
$P_{1}P_{2}=0$, $P_{1}+P_{2}=\mathbb{I}.$
Accordingly, $\operatorname{Tr}\!\left[P_{j}\rho(t)\right]
=\operatorname{Tr}\!\left[P_{j}\rho(0)\right]
~(j=1,2)$
gives the conserved population in each invariant subspace.

Within $\mathcal{H}_{1}$, the system relaxes to the restricted Gibbs state $\rho_{\mathrm{ss}}^{(1)}$, whereas the population in $\mathcal{H}_{2}$ remains trapped in the dark state
$\rho_{\mathrm{ss}}^{(2)}=|\varepsilon_{3}\rangle\langle\varepsilon_{3}|$.
For the  reservoir temperature $T>0$, and nonvanishing spectral density at relevant transition frequencies, every physically accessible asymptotic state can be written as a convex combination of these two steady states
\cite{VV2014,JT2021},
\begin{equation}
\rho_{\infty}=p\,\rho_{\mathrm{ss}}^{(1)}+
(1-p)\rho_{\mathrm{ss}}^{(2)},\quad 0\leq p\leq 1.
\label{convex}
\end{equation}
Since the total population within each decoupled subspace is separately conserved,  we can introduce  the conserved operator $\mathcal{I}=P_1-P_2$, whose trace $\mathrm{Tr}[\mathcal{I}\rho(t)]$ is a time-invariant quantity
and satisfies
\begin{equation}
\frac{d}{dt}\mathrm{Tr}\left[\mathcal{I}\rho(t)\right]=0.
\end{equation}
Taking the long-time limit gives
\begin{equation}
\mathrm{Tr}\left[\mathcal{I}\rho_{\infty}\right]
=\mathrm{Tr}\left[\mathcal{I}\rho(0)\right].
\end{equation}
Substituting Eq.~(\ref{convex}) yields
\begin{equation}
p=\frac{\mathrm{Tr}\left[\mathcal{I}
\left(\rho(0)-\rho_{\mathrm{ss}}^{(2)}\right)\right]}
{\operatorname{Tr}\left[\mathcal{I}
\left(\rho_{\mathrm{ss}}^{(1)}-
\rho_{\mathrm{ss}}^{(2)}\right)\right]}
\label{p}
\end{equation}
Thus, different initial populations in the two invariant subspaces lead to different values of $p$, accounting for the continuous variation of the long-time populations observed in Fig.~\ref{evolution}.

For the initial state
$|\psi(0)\rangle=\sin\theta\,|eg\rangle+\cos\theta\,|ge\rangle$,
the corresponding density matrix in the eigenbasis is
$\rho(0)=U|\psi(0)\rangle\langle\psi(0)|U^{\dagger}$.
Substituting $\rho(0)$ into Eq.~(\ref{p}), we obtain
\begin{equation}
p=\frac{1}{2}\left[1+\sin(2\theta)\right].
\end{equation}
Combining the convex combination in Eq.~(\ref{convex}) with the two steady states in Eqs.~(\ref{eq:38}) and (\ref{eq:39}), the asymptotic excited-state population of the first atom is
\begin{equation}
e_{1}(\infty)=\frac{(1+p)\gamma^{-}\gamma^{+}
+\Gamma^{-}\left[\gamma^{+}+(1-p)\Gamma^{+}\right]}
{2\left[\gamma^{-}\gamma^{+}+\Gamma^{-}\left(\gamma^{+}+
\Gamma^{+}\right)\right]}.
\end{equation}
This result explicitly shows that the long-time population depends continuously on the initial-state parameter $\theta$ through the conserved weight $p$.

\section{Conclusion}
\label{conclusion}

In summary, we have investigated Gibbs thermalization of two coherently coupled two-level atoms under three representative system-reservoir coupling configurations using the nonsecular Redfield master equation. We find that both independent reservoirs and a single local reservoir lead to a unique Gibbs steady state, despite their distinct relaxation dynamics. In contrast, symmetric coupling to a common reservoir gives rise to two linearly independent stationary states, leading to initial-state-dependent asymptotic behavior. Breaking the coupling symmetry removes this stationary-state degeneracy and restores the Gibbs state as the unique globally attractive steady state.

Our study extends the work of Liao \emph{et al.}~\cite{JQ2011}, who investigated independent and common reservoirs and identified antithermalization in the resonant common-reservoir configuration. In addition to introducing the single-local-reservoir configuration, we systematically characterize the stationary-state manifold of the common-reservoir system. By combining analytical solutions of the Redfield equation with Liouvillian spectral analysis, we demonstrate that the two stationary states span a continuous family of asymptotic states whose populations depend on the initial condition. We further establish that the degeneracy of the Liouvillian zero eigenvalue originates from an invariant dark state subspace protected by the symmetry of system reservoir coupling.

Our results further clarify the physical origin of nonunique thermalization. Rather than arising from the nonsecular terms of the Redfield equation, the breakdown of unique Gibbs thermalization is rooted in the symmetry of system reservoir coupling, which protects an invariant dark-state subspace. While the nonsecular Redfield equation captures this effect, the Lindblad equation employed for comparison predicts a unique Gibbs steady state in all three configurations. This distinction underscores the importance of preserving the relevant coupling symmetry in reduced dynamical descriptions. In contrast to nonequilibrium effects driven by temperature or chemical-potential differences~\cite{ZW2018,WZ2019}, the nonunique thermalization found here emerges from the intrinsic structure of system-reservoir coupling.

These findings demonstrate that the uniqueness of Gibbs thermalization depends not only on the system Hamiltonian and reservoir temperature, but also critically on the symmetry and structure of system reservoir coupling. Our work establishes a connection between dark-state protection, Liouvillian spectral degeneracy, and nonunique thermalization, providing a framework for understanding and controlling stationary states in open quantum systems.
\section*{Acknowledgments}

ZW are supported by the Natural Science Foundation of China (Grants No.~12375010),  DX is supported by the Science Challenge Project (Grant No. TZ2025017) and the Quantum Science and Technology Major Project of the National Science and Technology Major Project (Grant No. 2023ZD0300700).

\section*{DATA AVAILABILITY}

The data that support the findings of this article are not
publicly available. The data are available from the authors
upon reasonable request.


\end{document}